\documentclass[twocolumn,showpacs,preprintnumbers,amsmath,amssymb,eqsecnum]{revtex4}
\usepackage{dcolumn}
\usepackage{bm}
\usepackage[dvips]{graphicx}
\usepackage{wrapfig}
\usepackage{psfrag}
\begin{document}

%Преобразуем нумерацию формул
\renewcommand{\theequation}{\arabic{equation}}

\def\sh{\mathop{\rm sh}\nolimits}
\def\ch{\mathop{\rm ch}\nolimits}
\def\var{\mathop{\rm var}}\def\exp{\mathop{\rm exp}\nolimits}
\def\Re{\mathop{\rm Re}\nolimits}
\def\Sp{\mathop{\rm Sp}\nolimits}
\def\kp{\mathop{\text{\ae}}\nolimits}
\def\bk{{\bf {k}}}
\def\bp{{\bf {p}}}
\def\bq{{\bf {q}}}
\def\lra{\mathop{\longrightarrow}}
\def\Const{\mathop{\rm Const}\nolimits}
\def\sh{\mathop{\rm sh}\nolimits}
\def\ch{\mathop{\rm ch}\nolimits}
\def\var{\mathop{\rm var}}
\def\mK{\mathop{{\mathfrak {K}}}\nolimits}
\def\mR{\mathop{{\mathfrak {R}}}\nolimits}
\def\mv{\mathop{{\mathfrak {v}}}\nolimits}
\def\mV{\mathop{{\mathfrak {V}}}\nolimits}
\def\mD{\mathop{{\mathfrak {D}}}\nolimits}
\def\mN{\mathop{{\mathfrak {N}}}\nolimits}
\def\mS{\mathop{{\mathfrak {S}}}\nolimits}

\newcommand\ve[1]{{\mathbf{#1}}}

\def\Re{\mbox {Re}}
\newcommand{\Z}{\mathbb{Z}}
\newcommand{\R}{\mathbb{R}}
\def\mK{\mathop{{\mathfrak {K}}}\nolimits}
\def\mk{\mathop{{\mathfrak {k}}}\nolimits}
\def\mR{\mathop{{\mathfrak {R}}}\nolimits}
\def\mv{\mathop{{\mathfrak {v}}}\nolimits}
\def\mV{\mathop{{\mathfrak {V}}}\nolimits}
\def\mD{\mathop{{\mathfrak {D}}}\nolimits}
\def\mN{\mathop{{\mathfrak {N}}}\nolimits}
\def\ml{\mathop{{\mathfrak {l}}}\nolimits}
\def\mf{\mathop{{\mathfrak {f}}}\nolimits}
\newcommand{\ccm}{{\cal M}}
\newcommand{\cE}{{\cal E}}
\newcommand{\cV}{{\cal V}}
\newcommand{\cI}{{\cal I}}
\newcommand{\cR}{{\cal R}}
\newcommand{\cK}{{\cal K}}
\newcommand{\cH}{{\cal H}}
\newcommand{\cW}{{\cal W}}

\def\br{\mathop{{\bf {r}}}\nolimits}
\def\bS{\mathop{{\bf {S}}}\nolimits}
\def\bA{\mathop{{\bf {A}}}\nolimits}
\def\bJ{\mathop{{\bf {J}}}\nolimits}
\def\bn{\mathop{{\bf {n}}}\nolimits}
\def\bg{\mathop{{\bf {g}}}\nolimits}
\def\bv{\mathop{{\bf {v}}}\nolimits}
\def\be{\mathop{{\bf {e}}}\nolimits}
\def\bp{\mathop{{\bf {p}}}\nolimits}
\def\bz{\mathop{{\bf {z}}}\nolimits}
\def\bbf{\mathop{{\bf {f}}}\nolimits}
\def\bb{\mathop{{\bf {b}}}\nolimits}
\def\ba{\mathop{{\bf {a}}}\nolimits}
\def\bx{\mathop{{\bf {x}}}\nolimits}
\def\by{\mathop{{\bf {y}}}\nolimits}
\def\br{\mathop{{\bf {r}}}\nolimits}
\def\bs{\mathop{{\bf {s}}}\nolimits}
\def\bH{\mathop{{\bf {H}}}\nolimits}
\def\bk{\mathop{{\bf {k}}}\nolimits}
\def\be{\mathop{{\bf {e}}}\nolimits}
\def\bnul{\mathop{{\bf {0}}}\nolimits}
\def\bq{{\bf {q}}}

\newcommand{\oV}{\overline{V}}
\newcommand{\vkp}{\varkappa}
\newcommand{\os}{\overline{s}}
\newcommand{\opsi}{\overline{\psi}}
\newcommand{\ov}{\overline{v}}
\newcommand{\oW}{\overline{W}}
\newcommand{\oPhi}{\overline{\Phi}}

\def\mI{\mathop{{\mathfrak {I}}}\nolimits}
\def\mA{\mathop{{\mathfrak {A}}}\nolimits}

\def\st{\mathop{\rm st}\nolimits}
\def\tr{\mathop{\rm tr}\nolimits}
\def\sign{\mathop{\rm sign}\nolimits}
\def\d{\mathop{\rm d}\nolimits}
\def\const{\mathop{\rm const}\nolimits}
\def\O{\mathop{\rm O}\nolimits}
\def\Spin{\mathop{\rm Spin}\nolimits}
\def\exp{\mathop{\rm exp}\nolimits}
\def\SU{\mathop{\rm SU}\nolimits}
\def\mU{\mathop{{\mathfrak {U}}}\nolimits}
\newcommand{\cU}{{\cal U}}
\newcommand{\cD}{{\cal D}}

\def\mI{\mathop{{\mathfrak {I}}}\nolimits}
\def\mA{\mathop{{\mathfrak {A}}}\nolimits}
\def\mU{\mathop{{\mathfrak {U}}}\nolimits}

\def\st{\mathop{\rm st}\nolimits}
\def\tr{\mathop{\rm tr}\nolimits}
\def\sign{\mathop{\rm sign}\nolimits}
\def\d{\mathop{\rm d}\nolimits}
\def\const{\mathop{\rm const}\nolimits}
\def\O{\mathop{\rm O}\nolimits}
\def\Spin{\mathop{\rm Spin}\nolimits}
\def\exp{\mathop{\rm exp}\nolimits}

\title{Local vacuum temperature in Schwarzschild-de Sitter space}

\author {S.N. Vergeles\vspace*{4mm}\footnote{{e-mail:vergeles@itp.ac.ru}}}

\affiliation{Landau Institute for Theoretical Physics,
Russian Academy of Sciences,
Chernogolovka, Moscow region, 142432 Russia \linebreak
and   \linebreak
Moscow Institute of Physics and Technology, Department
of Theoretical Physics, Dolgoprudnyj, Moskow region,
141707 Russia}

\begin{abstract} In Schwarzschild–de Sitter (SdS) spacetime, the local vacuum temperature between the two horizons is calculated. In the immediate vicinity of both horizons (the black hole horizon and the de Sitter horizon), the temperatures are calculated exactly and are given by algebraic expressions that depend on the model parameters. In the case of the disappearance of the Hubble parameter we arrive at the temperature of the black hole horizon calculated by Hawking and Hartle and Hawking, while in the case of a black hole’s disappearance, we obtain the temperature of a de Sitter space horizon, as derived by  Gibbons and Hawking. In the region between the two horizons, the temperature value is determined by an integral of an elliptic type. We perform calculations using an improved version of Volovik’s method.
\end{abstract}


\maketitle

{\bf 1.} In this letter, we calculate the local vacuum temperature in a spacetime with the metric
\begin{gather}
\d s^2=\left(1-\frac{r_g}{r}-H^2r^2\right)\d t^2-\frac{\d r^2}{\left(1-\frac{r_g}{r}-H^2r^2\right)}
\nonumber \\
-r^2(\d\theta^2+\sin^2\theta\d\phi^2)
\label{Metric}
\end{gather}
in the space between two horizons. This metric is the metric of a de Sitter space containing a black hole.
In the limiting cases $H\rightarrow0$ or $r_g\rightarrow0$, only one horizon remains: in the first case, the black hole horizon, and in the second, the de Sitter space horizon. In both of these limiting cases, the temperatures and entropies of the horizons were calculated, and some thermodynamic properties of the systems were examined (see \cite{hartle1976path,gibbons1977cosmological,hawking1982black}). However, these studies employed a methodology that did not allow for the calculation of the local vacuum temperature outside the horizon. A solution, albeit an incomplete one, was found in the works of Volovik
\cite{volovik2024thermodynamics,volovik2023painleve,volovik2023global}. This method can be formulated simply and elegantly using the example of de Sitter space. To do this, it is necessary to use local coordinates in which the metric is stationary. For example, this could be a metric (\ref{Metric}) in which we have set
$r_g=0$. Since the metric is stationary, the particle's Hamiltonian is conserved along its (quasi)classical trajectory. In other words, in the Hamilton-Jacobi equation, the time derivative of the particle's action is a constant (the chemical potential $\tilde{\mu}$). This fact makes it possible to express a particle's momentum in terms of its radius and chemical potential when the particle moves along the radius. In this example, the particle’s motion begins at point $r=0$, which will be explained below. If the chemical potential is less than the rest energy of a particle, then in classical mechanics, motion is forbidden. However, within the framework of quantum mechanics, in the example under consideration, the particle passes under the barrier and becomes a real particle. The probability of tunneling through a barrier is calculated according to the semiclassical rule, and it is proportional to
\begin{gather}
w\sim\exp\left(-2\int_0^{\tilde{r}}|\mbox{Im} \ p(r')|\d r'\right)=\exp\left(-\frac{\pi E}{H}\right).
\label{Probability}
\end{gather}
Here, $E=m-\tilde{\mu}$ is the energy that the vacuum transfers to a particle as it passes through a barrier; when $\tilde{r}=H^{-1}\sqrt{1-\tilde\mu^2/m^2}$, the particle emerges from the barrier and becomes real: $p(\tilde{r})=0$. Equation (\ref{Probability}) shows that the quantity $T_{vac}=H/\pi$ plays the role of a local vacuum temperature. In the case of de Sitter space, the local temperature cannot depend on the point in space, nor on the observer's velocity. This fact is a consequence of the symmetry group of 4D de Sitter space being ten-parameter.

From the given formulas it is clear that in the case of $\tilde{\mu}\rightarrow+0$ we have $\tilde{r}\rightarrow H^{-1}-0$. In other words, in this case, the particle at point $r=0$ is virtual, and it becomes a real particle with energy $m$ at point $r=H^{-1}-0$. As previously stated, the classical momentum of a particle created from the vacuum is equal to zero. However, in quantum mechanics, the momentum of a particle that is at least partially localized cannot be zero, due to the uncertainty principle. Therefore, from the above we have
\begin{gather}
\langle\hat{p}\rangle=0.
\label{Uncertainty}
\end{gather}
It follows from equation (\ref{Uncertainty}) that half of the particles will fly beyond the horizon and will be fundamentally unobservable at the point $r=0$. But the other half of the produced thermal particles will be, in principle, observable at a given point $r=0$. Therefore, the local vacuum temperature $T_{vac}$ is twice the temperature of the horizon in de Sitter space $T_{GH}$ calculated in \cite{gibbons1977cosmological}:  $T_{vac}=2T_{GH}$. We adhere to the formulated explanation of the relationship between the local vacuum temperature and the horizon temperature.

However, other explanations for the aforementioned discrepancy in temperature values are also possible. For example, in the works \cite{hughes2025topological,volovik2025black}, a topological approach is applied to solving the problem. \\

{\bf 2.} Next, we study a space with a metric (\ref{Metric}). The function $f=1-r_g/r-H^2r^2=
1-\rho_g/\rho-\rho^2$ has a maximum at the point
\begin{gather}
\rho_0=\left(\frac{\rho_g}{2}\right)^{1/3},
\quad f_{max}=1-3\left(\frac{\rho_g}{2}\right)^{2/3}.
\label{Maxim}
\end{gather}
We introduced the notation $\rho\equiv Hr$, so that $\rho_g=Hr_g$ and $\rho_0=Hr_0$.
The condition that the function $f$ be positive near its maximum imposes a constraint
\begin{gather}
\rho_g<\frac{2}{3\sqrt{3}}
\label{Constraint}
\end{gather}
Constraint (\ref{Constraint}) implies that the multiplier $f$ before $\d t^2$ is positive within a certain interval of the variable $r$.

We assume $\hbar=c=1$, unless otherwise specified.

Since the metric (\ref{Metric}) is stationary, the Hamilton-Jacobi equation for the classical action of a massive particle
\begin{gather}
g^{\mu\nu}\frac{\partial S}{\partial x^{\mu}}\frac{\partial S}{\partial x^{\nu}}=m^2.
\label{Hamilton-Jacobi}
\end{gather}
possesses an integral of motion $\partial S/\partial t=-\tilde{\mu}=\const$. Next, we consider the motion of a particle only along the radius. In this case, equation (\ref{Hamilton-Jacobi}) and the integral of motion make it possible to express the particle's momentum $p(r,\mu)\equiv\partial S/\partial r$ in terms of the radius $r$ and the chemical potential $\tilde{\mu}$:
\begin{gather}
p(r,\mu)=im\frac{\sqrt{\lambda}}{\lambda+\mu^2}, \quad \mu\equiv\tilde{\mu}/m,
\nonumber \\
\lambda=f-\mu^2=1-\mu^2-\frac{\rho_g}{\rho}-\rho^2.
\label{Momentum}
\end{gather}
Here, the value of a particle's momentum under the barrier is written out—a value that applies to a particle located near $\rho=\rho_0$ at a certain chemical potential within the range
\begin{gather}
0<\mu<\sqrt{f_{max}}.
\label{MU_range}
\end{gather}
Inequality (\ref{MU_range}) implies that in some neighborhood of the point $\rho_0$, the function $\lambda$
is greater than zero—that is, the expression under the square root in (\ref{Momentum}) is positive, and the particle is located beneath the barrier.

We will need the roots of the cubic equation $\lambda=0$. Given constraints (\ref{Constraint}) and (\ref{MU_range}), all three roots of this equation are real; however, one of them is negative and therefore lacks any physical meaning in this context. Let us denote the positive roots as $\rho_1$ and $\rho_2$: $0<\rho_1<\rho_0<\rho_2$. Note that in the domain $\rho_1<\rho<\rho_2$, the function $f=\lambda+\mu^2>0$.
We will need the explicit form of these roots:
\begin{gather}
\rho_{1,2}=-\frac{A+\overline{A}}{2}\pm i\frac{\sqrt{3}}{2}(A-\overline{A}),
\nonumber \\
A(\rho_g,\mu)=-\left\{\frac{\rho_g}{2}-i\sqrt{\left(\frac{1-\mu^2}{3}\right)^3-\left(\frac{\rho_g}{2}\right)^2}\right\}^
{1/3}.
\label{Roots}
\end{gather}
It can be seen from the relation (\ref{Momentum}) that in the case $\mu\rightarrow+0$, $\rho_1$ approaches the black hole horizon (in the metric (\ref{Metric})) from above, while $\rho_2$ approaches the de Sitter horizon from below. On the other hand, if $\mu^2\rightarrow f_{max}-0$, then $\rho_1$ and $\rho_2$ tend to $\rho_0-0$ and $\rho_0+0$, respectively. As the chemical potential $\mu$ increases from zero to its maximum value, $(\rho_0-\rho_1)$ and $(\rho_2-\rho_0)$ decrease monotonically within the specified limits.

Let a quasiparticle with chemical potential $\mu$ within the range (\ref{MU_range}) be located at $\rho=\rho_0$. Equation (\ref{Momentum}) shows that, within the framework of classical mechanics, such a particle cannot become real.
However, within the framework of quantum mechanics, we are dealing with a quasiparticle—or a particle bound by a certain potential—that can transform into a real particle by passing through a barrier. The probability of such a transformation is estimated semiclassically and is proportional to the expression:
\begin{gather}
\Gamma_i\sim\exp\left\{-2\left|\int_{\rho_0}^{\rho_i}\mbox{Im}\,p(r,\mu)\d r\right|\right\}, \quad i=1,2.
\label{Probability_2}
\end{gather}

In (\ref{Probability_2}) the (quasi)particle goes under the barrier at $\rho=\rho_0$. This fact requires an explanation, which is as follows. In classical mechanics, the concept of a "particle" is not linked to a spacetime coordinate system or to its metric. Conversely, in quantum field theory, the concept of a "particle" depends on the frame of reference in which the observation or detection of particles takes place.
In his famous paper \cite{unruh1976notes},  Unruh demonstrated the following: if a quantized field in Minkowski space—expressed in flat inertial coordinates—contains no excitations (i.e., no real particles), then in a coordinate system that is accelerating relative to those inertial coordinates, the field does exhibit excitations (particles). Thus, the concept of a "particle" loses its absolute meaning. However, in flat spacetime, using inertial coordinates, the concept of a "particle" in classical and quantum field theories coincides. Furthermore, according to the equivalence principle, a gravitational field can be created  within an accelerating reference frame, or eliminated (locally) inside a "freely falling elevator".
A mathematical model of a freely falling elevator is provided by Riemann normal coordinates, which can be constructed in the vicinity of any point. The key property of such coordinates is that the metric tensor has zero derivatives at the coordinate origin. Consequently, the Christoffel symbols at the center are equal to zero, and the motion of a free particle near the center follows a straight line in normal coordinates.
The latter property coincides, albeit locally, with the motion of a free particle in Minkowski space using inertial coordinates. However, the metric in normal coordinates generally depends on time. In the case of metric (\ref{Metric}), the situation near $\rho=\rho_0$ is as follows: the derivative of the metric tensor with respect to the $r$ vanishes locally, and its derivative with respect $t$ vanishes globally. Consequently, the concept of a "particle" in classical and quantum field theories coincides near $\rho=\rho_0$. The last statement becomes incorrect near other points.

It should be noted here that, within the region of SdS spacetime  where we study the motion of a particle, the stationary-phase method is valid for a quantum particle. This is why the semiclassical approximation works. However, in the case of a quantum particle propagating from a black hole singularity to an observer beyond the horizon, the stationary-phase method cannot be applied directly \cite{hartle1976path}. To do so, it is necessary to treat the coordinates of the starting point of propagation as complex.

The integral in the exponent in (\ref{Probability_2}), which depends on two parameters $\rho_g$ and $\mu$, contains all the information about the local vacuum temperature.
To determine it, one must take into account that the temperature in question depends on the radius ($\rho_1$ or $\rho_2$). These radii are uniquely determined by the chemical potential $\mu$, which in turn is uniquely related to the quasiparticle energy $E$.
If $\tau$ is the proper time at point $\rho_0$, then we have $\d s=\d\tau=\sqrt{f_{\max}}\d t$, and therefore $\d\tilde{\mu}=\sqrt{f_{\max}}\d E$. Let us express probability (\ref{Probability_2}) as
$\Gamma_i\sim\exp(-\Phi_i)$. Then the local temperature at the point $\rho_i$ is determined according to
\begin{gather}
\frac{1}{T(\rho_i)}=\frac{\partial\Phi_i}{\partial\tilde{\mu}}\frac{\partial\tilde{\mu}}{\partial E}
\nonumber
\end{gather}
or, in more detail,
\begin{gather}
\frac{1}{T(\rho_i)}=\frac{2\mu}{H}\left|\int_{\rho_0}^{\rho_i}\frac{\sqrt{f_{\max}}\d\rho}
{\sqrt{\lambda}(\lambda+\mu^2)}\right|.
\label{Temperature}
\end{gather}

Integral (\ref{Temperature}) is an elliptic integral.
We will calculate the value of this integral analytically for only three values of the radius. For other values of the radius, numerical results are provided.

a) $\mu=\sqrt{f_{max}}(1-\epsilon)$, $\epsilon\rightarrow+0$. In this case, the particle emerges from beneath the barrier in the immediate vicinity of $\rho_0$, so that the function $\lambda$ can be expanded in terms of $(\rho-\rho_0)$, while the function $f=\lambda+\mu^2$ can be evaluated at the point $\rho_0$.
Using (\ref{Momentum}) and (\ref{Temperature}), we obtain:
\begin{gather}
\frac{1}{T_0}=\frac{2f_{max}}{H}\int_{\rho_0}^{\rho_0+\sqrt{\frac{2f_{max}\epsilon}{3}}}
\frac{\d\rho}{\sqrt{2f_{max}\epsilon-3(\rho-\rho_0)^2}f_{max}}
\nonumber \\
=\frac{\pi}{\sqrt{3}H} \longrightarrow T_0=\frac{\sqrt{3}H}{\pi}.
\label{Temperature_0}
\end{gather}
This result was obtained by G.E. Volovik \cite{volovik2023global}.

b) The case $\mu\rightarrow+0$, $\rho_1$ approaches the black hole horizon. The integration in (\ref{Temperature}) is performed over the interval $\rho_1<\rho<\rho_0$. In this case, it is convenient to switch from integration with respect to the variable $\rho$ to integration with respect to the variable $\lambda$ in the integral (\ref{Temperature}). We have $\d\lambda=(\rho_g/\rho^2-2\rho)\d\rho$, and therefore
\begin{gather}
\frac{1}{T(\rho_1)}=\frac{2\mu}{H}\int_0^{\infty}\frac{\sqrt{f_{\max}}\d\lambda}
{(\rho_g/\rho^2-2\rho)\sqrt{\lambda}(\lambda+\mu^2)}.
\label{Temperature_1}
\end{gather}
Here, the upper limit of integration is set to infinity, since the integral converges for $\lambda\sim\mu^2\rightarrow0$. For this same reason, a substitution $(\rho_g/\rho^2-2\rho) \rightarrow(\rho_g/\rho_1^2-2\rho_1)$ can be made. Thus
\begin{gather}
\frac{1}{T(\rho_1)}=\frac{2\sqrt{f_{\max}}}{H(\rho_g/\rho_1^2-2\rho_1)}\int_0^{\infty}\frac{\mu\d\lambda}
{\sqrt{\lambda}(\lambda+\mu^2)}
\nonumber \\
=\frac{2\pi r_g\sqrt{f_{\max}}}{\rho_g(\rho_g/\rho_1^2-2\rho_1)}.
\label{Temperature_11}
\end{gather}
According to what was stated above, the temperature of a black hole horizon in SdS space is equal to
\begin{gather}
T_{SdS1}=\frac{\rho_g(\rho_g/\rho_1^2-2\rho_1)}{4\pi r_g\sqrt{f_{\max}}}.
\label{Temp_Black_Hole_in_SdS}
\end{gather}
The expression (\ref{Temp_Black_Hole_in_SdS}) is exact.  Here the value of $\rho_1$ is calculated according to (\ref{Roots}) for the case where $\mu=0$. In the case $r_g=\const$, $H\rightarrow0$, we have
$\rho_1\rightarrow\rho_g+0\rightarrow0$, and the temperature (\ref{Temp_Black_Hole_in_SdS}) reduces to the temperature of a black hole horizon, as calculated by Hawking \cite{hawking1982black}:
\begin{gather}
T_{SdS1}\rightarrow T_H=\frac{1}{4\pi r_g}=\frac{\hbar c}{4\pi r_g}.
\label{Temp_Black_Hole_Hawking}
\end{gather}

c)  The case $\mu\rightarrow+0$, $\rho_2$  approaches the horizon of de Sitter space. Calculations analogous to those presented in Item b) transform the integral ({\ref{Temperature}) into the form
\begin{gather}
\frac{1}{T(\rho_2)}=\frac{\sqrt{f_{\max}}}{H(\rho_2-\rho_g/2\rho_2^2)}\int_0^{\infty}\frac{\mu\d\lambda}
{\sqrt{\lambda}(\lambda+\mu^2)}
\nonumber \\
=\frac{\pi\sqrt{f_{\max}}}{H(\rho_2-\rho_g/2\rho_2^2)}.
\label{Temp_de_Sit_in_SdS}
\end{gather}
Thus, the exact value of the temperature of the outer horizon in de SdS space is given by
\begin{gather}
T_{SdS2}=\frac{H(\rho_2-\rho_g/2\rho_2^2)}{2\pi\sqrt{f_{\max}}}.
\label{Temp_de_Sit_in_SdS_2}
\end{gather}
In the limiting case where a black hole disappears—that is, in the case  $r_g\rightarrow0$, $H=\const$, $\rho_2\rightarrow1$—temperature (\ref{Temp_de_Sit_in_SdS_2}) reduces to the Gibbons-Hawking temperature
\cite{gibbons1977cosmological}:
\begin{gather}
T_{SdS2}\longrightarrow T_{GH}=\frac{H}{2\pi}=\frac{\hbar H}{2\pi}.
\label{GH}
\end{gather}

d) In conclusion, we present the values of the local temperature between two horizons in the SdS space,
obtained by means of numerical analysis. In the tables, the parameter $\rho_g$ is fixed along each row, while the chemical potential $\mu$ is fixed in each column.
The first table presents temperature values in the region between the black hole horizon and the parameter $\rho_0$, while the second table covers the region between $\rho_0$ and the dS horizon.

\begin{table}[h]
    \centering
    \begin{tabular}{|c|c|c|c|c|c|c|c|c|c|}
        \hline
        \begin{picture}(20,9.5)
        \put(0,0){$\rho$}
        \put(15,5){$\mu$}
        \put(-2,9.5){\line(2,-1){25}}
        \end{picture}
        & 0.1 & 0.2 & 0.3 & 0.4 & 0.5 & 0.6 & 0.7 & 0.8 & 0.9 \\
        \hline
        0.2 & 1,328 & 1,178 & 1,049 & 0,970 & 0,827 & - & - & - & - \\
        \hline
        0.02 & 0,707 & 0,579 & 0,454 & 0,381 & 0,297 & 0,244 & 0,195 & 0,146 & 0,095 \\
        \hline
        0.002 & 0,362 & 0,213 & 0,157 & 0,112 & 0,090 & 0,071 & 0,063 & 0,040 & 0,025 \\
        \hline
    \end{tabular}
    \caption{Temperature in the part of space $\rho_1<\rho<\rho_0$. The temperature $T(\rho,\mu)$ is obtained by multiplying a constant value $1/(2\pi r_g)$ by the number in the cell with the corresponding parameters $\rho$ and $\mu$.}
    \label{tab:example}
\end{table}

\begin{table}[h]
    \centering
    \begin{tabular}{|c|c|c|c|c|c|c|c|c|c|}
        \hline
        \begin{picture}(20,9.5)
        \put(0,0){$\rho$}
        \put(15,5){$\mu$}
        \put(-2,9.5){\line(2,-1){25}}
        \end{picture}
        & 0.9 & 0.8 & 0.7 & 0.6 & 0.5 & 0.4 & 0.3 & 0.2 & 0.1 \\
        \hline
        0.2 & - & - & - & - & 1,511 & 1,323 & 1,381 & 1,347 & 1,308 \\
        \hline
        0.02 & 1,411 & 1,240 & 1,212 & 1,107 & 1,143 & 1,140 & 1,104 & 1,121 & 1,114 \\
        \hline
        0.002 & 1,162 & 1,110 & 1,091 & 1,064 & 1,066 & 1,049 & 1,006 & 1,038 & 1,055 \\
        \hline
    \end{tabular}
    \caption{Temperature in the part of space $\rho_0<\rho<\rho_2$. The temperature $T(\rho,\mu)$ is obtained by multiplying a constant value $H/\pi$ by the number in the cell with the corresponding parameters $\rho$ and $\mu$.}
    \label{tab:example}
\end{table}

From the tables it is clear that the temperature drops as one moves away from the horizon of the black hole towards the horizon of de Sitter space, and the drop slows down at $r>r_0$.

\begin{acknowledgments}

We are grateful to A.Ya. Maltsev for significant assistance in solving mathematical issues.
This work was carried out as a part of the State Program FFWR-2024-0011.

\end{acknowledgments}

%\bibliography{Thermodynamics_SdS}

\end{document}